\documentclass[11pt,a4paper]{article}
\usepackage[T1]{fontenc}
\usepackage{lmodern,amsmath,amssymb,amsthm,mathtools}
\usepackage[margin=30mm]{geometry}
\usepackage[hidelinks]{hyperref}
\newtheorem{theorem}{Theorem}
\newtheorem{lemma}[theorem]{Lemma}
\newtheorem{proposition}[theorem]{Proposition}
\newtheorem{remark}[theorem]{Remark}

\title{Rotational invariance of the $\Phi^4$ model on the plane}
\author{Paweł Duch}
\date{\today}

\begin{document}

\maketitle

\begin{abstract}
We adapt the argument for rotational invariance developed in the recent construction of the four-dimensional Yang--Mills model to the simpler setting of the $\Phi^4_2$ model on the plane.
We prove that every translation-invariant probability measure satisfying
reflection positivity, the integration-by-parts formula and suitable regularity and integrability assumptions is Euclidean invariant.
\end{abstract}

\section{Introduction and main result}

Rotational invariance is one of the fundamental requirements of Euclidean quantum field theory, playing an essential role in the Osterwalder--Schrader reconstruction of a relativistic quantum field theory.
Although the formal path integrals defining Euclidean quantum fields are typically manifestly rotation invariant, establishing this property in rigorous non-perturbative constructions is usually a nontrivial task, since the commonly used regularizations generally break rotational symmetry.
In particular, rotational invariance is not established in several constructions of the $\Phi^4$ measure, including the construction based on skeleton inequalities~\cite{BFS} and the recent constructions based on PDE coercive estimates~\cite{GH21,DGR}.

We develop a new approach to proving rotational invariance of Euclidean quantum field theories, inspired by the argument introduced in the recent construction of the four-dimensional Yang--Mills model~\cite{YM1,YM2}.
We illustrate its effectiveness in the case of the $\Phi^4_2$ model on the plane.
Let $\nu$ be the Gaussian free field measure on $\mathcal S'(\mathbb R^2)$ with covariance operator $(1-\Delta)^{-1}$, and let
\begin{equation*}
 P(u)=\frac{\lambda}{4}u^4+\frac a2  u^2,
 \qquad \lambda>0,\quad a\in\mathbb R.
\end{equation*}
The $\Phi^4_2$ measure is formally given by
\begin{equation*}
 \mu(\mathrm{d}\phi)
 =
\frac1Z\exp\left(-\int_{\mathbb R^2}
 :\!P(\phi(x))\!:\,\mathrm{d}x\right) \nu(\mathrm{d}\phi),
\end{equation*}
where the Wick ordering is with respect to $\nu$.

To formulate our main result, we first introduce some notation.
Fix a nonnegative radial function $\rho\in C_c^\infty(\mathbb R^2)$ of integral one which equals one in a neighbourhood of the origin.
For $\varepsilon>0$, set
\begin{equation*}
 \rho_\varepsilon(x)=\varepsilon^{-2}\rho(x/\varepsilon),
 \qquad
 \phi_\varepsilon=\rho_\varepsilon*\phi,
 \qquad
 c_\varepsilon=\mathbb E_\nu[\phi_\varepsilon(0)^2].
\end{equation*}
We denote by $H_n(u;c)$ the Hermite polynomials defined by
\begin{equation*}
 H_n(u;c)
 =\left.\partial_t^n\exp(tu-ct^2/2)\right|_{t=0}.
\end{equation*}
We denote the limit of the mollified Wick powers $H_n(\phi_\varepsilon;c_\varepsilon)$ as $\varepsilon\downarrow0$ by $:\!\phi^n\!:$.
We write $\mathcal C^\alpha=B^\alpha_{\infty,\infty}$ for the H\"older--Besov spaces and use the notation
\begin{equation*}
 u_\varepsilon\longrightarrow u
 \quad\text{in }L^p(\mu;\mathcal C^\alpha_{\mathrm{loc}})
\end{equation*}
to mean that $\chi u_\varepsilon\to\chi u$ in $L^p(\mu;\mathcal C^\alpha(\mathbb R^2))$ for every $\chi\in C_c^\infty(\mathbb R^2)$.

An observable is a measurable functional of the field $\phi$.
It is said to be supported in an open set $U\subset\mathbb R^2$ if it is measurable with respect to the sigma-algebra generated by $\phi(h)$ with $h\in C_c^\infty(U)$.
An observable is called local if it is supported in a bounded open set.
A cylinder observable is a functional of the form
\begin{equation*}
 F(\phi)=g(\phi(h_1),\ldots,\phi(h_n)),
 \qquad 
  h_1,\ldots,h_n\in C_c^\infty(\mathbb R^2),
\end{equation*}
where $g$ is measurable.
We call it smooth, bounded smooth, or polynomial if $g\in C^\infty(\mathbb R^n)$, $g\in C_b^\infty(\mathbb R^n)$, or $g$ is a polynomial, respectively.
For a smooth cylinder observable $F$, we define
\begin{equation*}
 DF(\phi)=
 \sum_{i=1}^n
 (\partial_i g)(\phi(h_1),\ldots,\phi(h_n))h_i,
\qquad
 D_fF(\phi)=\langle f, DF(\phi)\rangle,
\end{equation*}
for $f\in\mathcal S'(\mathbb R^2)$, where the bracket denotes the distributional pairing.

For $i=1,2$, denote by $S_i$ the reflection with respect to the coordinate line $x_i=0$ and by 
\begin{equation}\label{eq:def-theta}
 \vartheta_i F(\phi)=F(\phi\circ S_i)
\end{equation} 
its action on observables.
A probability measure $\mu$ is reflection positive with respect to this line if
\begin{equation*}
 \mathbb E_\mu[\overline{\vartheta_i F}F] \geq0
\end{equation*}
for every bounded complex cylinder observable $F$ supported in the half-plane $x_i>0$.

\begin{theorem}\label{thm:intrinsic}
 Let $\mu$ be a probability measure on $\mathcal S'(\mathbb R^2)$,
 invariant under spatial translations and both coordinate reflections,
 and reflection positive with respect to both coordinate lines.
 Write $\mathbb{E}$ for expectation with respect to $\mu$.
 Assume that:
 \begin{enumerate}
 \item For $1\leq n\leq3$,
 $1\leq p<\infty$ and $\kappa>0$, the mollified Wick powers
 $H_n(\phi_\varepsilon;c_\varepsilon)$ converge to
 $:\!\phi^n\!:$ in
 $L^p(\mu;\mathcal C^{-\kappa}_{\mathrm{loc}})$ as
 $\varepsilon\downarrow0$. We set
 \begin{equation}\label{eq:Wprime}
  W'=\,:\!P^{(1)}(\phi)\!:
  =\lambda:\!\phi^3\!:+a\phi.
 \end{equation}
 \item For every $h\in C_c^\infty(\mathbb{R}^2)$ and bounded smooth cylinder observable
 $G$, the integration-by-parts identity (also called the Schwinger--Dyson identity) holds:
 \begin{equation}\label{eq:SD}
  \mathbb{E}[D_hG]
   =
  \mathbb{E}[(\phi((1-\Delta)h)+W'(h))G].
 \end{equation}
 \end{enumerate}
 Then $\mu$ is Euclidean invariant.
\end{theorem}

\begin{remark}
The assumption of reflection invariance is redundant as it follows from reflection positivity and translation invariance.
\end{remark}

\begin{remark}
Let $\mu$ be a reversible invariant measure for the Langevin dynamics
\begin{equation*}
 \partial_t X=-(1-\Delta)X-\lambda:\!X^3\!:-aX+\sqrt2\,\xi,
\end{equation*}
where $\xi$ is space-time white noise on $\mathbb R\times\mathbb R^2$.
Assumption~(1) follows from stationarity, the Da Prato--Debussche decomposition and the coming-down-from-infinity estimates \cite{DPD,MWplane,GH}.
By It\^o's formula, reversibility gives
$$
 -\mathbb{E}[F\mathcal LG]=\mathbb{E}[\langle DF,DG\rangle_{L^2}],
$$
where $\mathcal L$ is the generator of the dynamics and $DF$ is the functional derivative.
Taking $G(\phi)=\phi(h)$ gives \eqref{eq:SD}, since
$$
 \mathcal LG(\phi)=-\phi((1-\Delta)h)-W'(h).
$$
\end{remark}

\begin{remark}
The hypotheses of the theorem hold for every weak accumulation point, as $L\to\infty$, of the periodic Gibbs measures on the tori  $\mathbb{T}_L^2=(\mathbb{R}/L\mathbb Z)^2$,
\begin{equation}\label{eq:gibbs}
 \mu_L(\mathrm{d}\phi)=\frac{1}{Z_L}
 \exp\left(-\int_{\mathbb{T}_L^2}:P(\phi(x)):_L\,\mathrm{d} x\right)\nu_L(\mathrm{d}\phi),
 \qquad \nu_L=\mathcal N(0,(1-\Delta_L)^{-1}),
\end{equation}
viewed as measures on $\mathcal S'(\mathbb R^2)$.
\end{remark}

\begin{remark}
The theorem extends in a natural way to models with $\mathbb R^N$-valued fields and a polynomial interaction $P:\mathbb R^N\to\mathbb R$ of even degree $2m$ satisfying the coercivity condition
$
P(u)\geq c|u|^{2m}-C
$
for some $c>0$ and $C<\infty$, provided that assumption~(1) holds for all mixed Wick powers up to total degree $2m-1$ and the integration-by-parts identity in assumption~(2) is modified accordingly. 
In particular, the method is applicable to models for which the ferromagnetic correlation inequalities are not applicable.
\end{remark}

\paragraph{Proof idea and comparison with~\cite{YM1,YM2}.}
The proof of the above theorem has two steps.
First, using the integration-by-parts identity, we derive a Ward identity expressing the infinitesimal variation of the expectation of an observable under compactly supported spatial transformations in terms of correlations involving the stress-energy tensor.
At the formal level, this is a standard identity in quantum field theory.
A related use of integration by parts to derive Ward identities can be found in the probabilistic construction of Liouville conformal field theory~\cite{KRV}.
Rather than constructing the correlations involving the stress-energy tensor, we use the integration-by-parts identity again to express these correlations in terms of correlations of local $L^2$ observables.
Next, we consider spatial transformations that agree with a rotation in increasingly large regions.
Using reflection positivity and the specific reflection parities of the local observables appearing in the Ward identity,
we show that the contributions from the region where the transformation deviates from a rotation vanish in the limit.
This yields rotational invariance of the measure.

Our proof is strongly inspired by the approach of~\cite{YM1,YM2}.
These works first construct correlation functions of local composite fields including the conserved symmetric stress-energy tensor.
The Ward identities are then established by relating the fluxes of this tensor through small spheres surrounding the points at which the local fields are evaluated to the infinitesimal deformations by generators of translations and rotations.
In contrast, we work directly with a probability measure on $\mathcal S'(\mathbb R^2)$ and derive the Ward identity directly from the integration-by-parts identity.
Moreover, we avoid the construction of the stress-energy tensor itself, whose kinetic part does not define a square-integrable random distribution even in the free theory.
Both proofs rely crucially on reflection positivity, which is used to control contributions at large distances arising when applying the Ward identity with a compactly supported vector field locally generating a rotation. 
The application of reflection positivity to study the long-distance behaviour of correlation functions has a long history in statistical mechanics~\cite{FSS,FILS}.

The Yang--Mills argument performs the Osterwalder--Schrader construction of the Hilbert space representation with respect to two coordinate directions and compares the resulting spectral representations of the same correlation function. 
To control the boundary contribution in the Ward identity one uses the fact that the two spectral representations of the correlation functions of fields that are even under one coordinate reflection and odd under another give opposite sign constraints.

Our argument instead is based on the fact that for local observables which are odd under reflection, reflection positivity implies nonpositivity of correlations at sufficiently large distances, 
whereas ordinary positivity of the probability measure obviously ensures nonnegativity of the variance. 
Note that the latter property is not known in the Yang--Mills construction, which is formulated at the level of correlation functions, which need not be moments of a probability measure.

An extension of our approach to the $\Phi^4_3$ model would require a different ultraviolet argument, since even for the three-dimensional free field the Wick-ordered cube at a fixed time is not well-defined as a random distribution, which is needed for our proof to work. 
On the other hand, in three dimensions the off-diagonal stress components have opposite reflection parities in different coordinate directions, 
which should make the infrared strategy of~\cite{YM1,YM2} applicable.
It would be interesting to investigate whether a combination of
this infrared argument with a suitable construction of local
stress-energy tensor representatives can give rotational invariance of the $\Phi^4_3$ model.

\paragraph{Other approaches.}
We briefly review other methods for establishing rotational invariance of Euclidean quantum theories.

By Euclidean covariance of the Langevin dynamics, uniqueness of its invariant measure implies Euclidean invariance of the measure.
This argument applies to the $\Phi^4_2$ and $\Phi^4_3$ models as well as the fractional $\Phi^4_2$ model in the high-temperature regime~\cite{BDW,DHYZ,DG}.

Nelson's argument, presented in~\cite{GRS}, applies to ferromagnetic scalar models with even interaction potentials, possibly with a linear magnetic field term.
It relies on a suitable choice of boundary conditions for which the Griffiths inequalities imply that, for two bounded domains $\Lambda_1\subset\Lambda_2$, the Schwinger functions (smeared against nonnegative test functions supported in $\Lambda_1$) are no smaller in $\Lambda_2$ than in $\Lambda_1$.
Together with uniform moment bounds, this monotonicity yields the existence of the infinite volume limit and its independence of the choice of a sequence of domains $(\Lambda_i)_i$ converging to $\mathbb R^2$.
Euclidean invariance of the limiting measure then follows from the Euclidean covariance of the finite-volume measures.

The construction developed in~\cite{DDJ} uses spheres of increasing radii instead of torus approximations as infrared regularization.
Euclidean invariance is inherited from the full $O(3)$ symmetry of the approximating measures exploiting the fact that both rotations and translations of the plane can be obtained as limits of certain rotations of the spheres.

Both of the last two approaches were primarily developed for polynomial models in two dimensions. 
Neither of them requires uniqueness of the Gibbs measures or a small-coupling assumption (high-temperature regime).
The method based on spherical approximations does not require ferromagnetic correlation inequalities and applies to any stable polynomial interaction.

The renormalization group approach~\cite{Watanabe,Sigma} treats separately two sources of rotational symmetry breaking:
the microscopic lattice and the periodicity of the domain.
The former is addressed by a clever choice of differently oriented microscopic lattices that admit block-spin transformations onto the same coarse lattice.
This allows one to compare the corresponding effective interactions and exploit the irrelevance (in the RG sense) of lattice anisotropy under the renormalization group flow.
The latter is controlled by infrared estimates exploiting the exponential decay of correlations.

Another approach to rotational invariance relies on the spectral properties of the Hamiltonian and momentum operators in the Lorentzian formulation obtained by the Osterwalder--Schrader reconstruction.
The idea is due to Streater~\cite{Streater}, who studied quantum field theory models in Minkowski space and showed that one can deduce  Lorentz invariance from the relativistic spectrum condition, local commutativity and suitable bounds for the field operator.
As suggested by Sokal~\cite{Sokal}, and recently shown in~\cite{RPM1}, the spectrum condition follows from reflection positivity with respect to coordinate and diagonal hyperplanes in the Euclidean formulation.
The spectrum condition and suitable integrability estimates can be used to analytically continue the correlation functions in the rotation angle and control their growth.
One can combine these bounds with reflection positivity and discrete rotational symmetry to show that the correlation functions do not change if all points are simultaneously rotated by the same angle, which proves rotational invariance.
For the nearest-neighbour lattice approximations of the $\Phi^4_2$ and $\Phi^4_3$ models, the classification result of~\cite{GPPS} implies that every tempered translation-invariant infinite-volume Gibbs measure is a convex combination of the plus and minus states.
Since both states are reflection positive with respect to coordinate and diagonal hyperplanes, and reflection positivity is preserved under taking convex combinations, every such Gibbs measure has the required reflection positivity properties.
The integrability estimates are expected to follow by combining correlation inequalities with a priori estimates for the stochastic quantization equation.
Consequently, the spectral approach should give rotational invariance of all subsequential limits of periodic lattice approximations provided the infinite-volume limit is taken before the continuum limit.
Let us mention that an argument closely related to that of~\cite{RPM1} was recently used in~\cite{Qiu} to prove rotational invariance of the scaling limits of the two-point functions of several lattice models in three dimensions.

In contrast to methods relying on a particular choice of regularization or approximation, our result establishes rotational invariance directly from intrinsic properties of the limiting measure.

\section{The Ward identity}\label{sec:ward}

For a smooth cylinder observable $F$, we define
\begin{equation*}
 \operatorname{supp}F
 :=
 \overline{
 \bigcup_{\phi\in\mathcal S'(\mathbb R^2)}
 \operatorname{supp}DF(\phi)
 }.
\end{equation*}
For a smooth cylinder observable $F$, define
\begin{equation}\label{eq:delta_VF}
 \delta_V F(\phi)
 =
 \left.\frac{\mathrm{d}}{\mathrm{d}\varepsilon}
 F(\phi\circ(\mathrm{Id}+\varepsilon V))
 \right|_{\varepsilon=0}
 =
 D_{V\cdot\nabla\phi}F(\phi).
\end{equation}
For a smooth compactly supported divergence-free vector field~$V$, we write
\begin{equation*}
 e(V)_{ij}=\frac12(\partial_i V_j+\partial_j V_i)
\end{equation*}
for its symmetric gradient.
Note that the condition $\operatorname{div}V=0$ means that the flow generated by $V$ is volume-preserving, while the stronger condition $e(V)=0$ means that $V$ generates transformations preserving the Euclidean metric. 
In our argument, we consider compactly supported $V$ such that $\operatorname{div}V=0$ globally and $e(V)=0$ locally.

\begin{proposition}\label{prop:ward}
 Under the assumptions of Theorem~\ref{thm:intrinsic}, there exist real
 local observables $A_{ij}\in L^2(\mu)$, $i,j\in\{1,2\}$, and a constant $\ell>0$ such that:
 \begin{enumerate}
 \item The matrix $(A_{ij})$ is symmetric and traceless, and
 \begin{equation*}
  \vartheta_k A_{ij}=(-1)^{\delta_{ik}+\delta_{jk}} A_{ij},
  \qquad k=1,2,
 \end{equation*}
 where $\vartheta_i$ is the reflection operator defined by~\eqref{eq:def-theta}.
 \item For all smooth compactly supported divergence-free vector fields $V$
 and bounded smooth cylinder observables $F$ such that
 $$
 \operatorname{dist}(\operatorname{supp}e(V),\operatorname{supp}F)>\ell,
 $$ 
 we have
 \begin{equation}\label{eq:ward}
  \mathbb{E}[\delta_V F]=\sum_{i,j}\int_{\mathbb{R}^2}
  \partial_i V_j(x)\,\mathbb{E}[F\tau_x A_{ij}]\,\mathrm{d} x,
 \end{equation}
where $\tau_x F(\phi)=F(\phi(\cdot+x))$ denotes the translation of an observable by $x\in\mathbb R^2$.
 \end{enumerate}
\end{proposition}

By symmetry of $(A_{ij})$, the right-hand side of \eqref{eq:ward} depends on $V$ only through its symmetric gradient $e(V)$. 
We will apply the proposition to divergence-free vector fields $V$ that agree with the infinitesimal rotation on increasingly large neighbourhoods of $\operatorname{supp}F$. 
The assumption about separation of the supports is then automatically satisfied. 
In Section~\ref{sec:IR}, we will use the reflection parities of $A_{ij}$ and reflection positivity to show that the right-hand side of \eqref{eq:ward} tends to zero as the localisation is removed, which implies rotational invariance.

Since $\int \partial_i V_j(x)\,\mathrm{d} x=0$, we may centre the observables $A_{ij}$ and express the infinitesimal variation of $F$ in terms of covariances with local $L^2$ observables. 
If covariances of local observables decay exponentially,
rotational invariance follows immediately from \eqref{eq:ward}.
In Section~\ref{sec:IR}, we show that without using the decay of correlations.

Formally, the integration-by-parts identity~\eqref{eq:SD} gives the Ward identity
\begin{equation*}
 \mathbb{E}[\delta_V F]
 =
 \sum_{i,j}\int_{\mathbb{R}^2}
 \partial_i V_j(x)\,\mathbb{E}[F T_{ij}(x)]\,\mathrm{d}x,
\end{equation*}
where $T_{ij}$ is the stress-energy tensor, formally given by
\begin{equation*}
 T_{ij}
 =
 \partial_i\phi\,\partial_j\phi
 -\delta_{ij}
 \left(\frac12|\nabla\phi|^2+\tfrac12\phi^2+P(\phi)\right).
\end{equation*}
The main difficulty in making this identity rigorous is the fact that even for the two-dimensional free field, ordinary Wick ordering of $\partial_i\phi\,\partial_j\phi$ does not yield a square-integrable random distribution.

The key idea is to use the integration-by-parts identity \eqref{eq:SD} to justify the identity~\eqref{eq:basic}, which allows us to replace
$\partial_i\phi_\varepsilon(x)$ inside an expectation by the local field of positive regularity $B_i^\varepsilon(x)$ up to an extra term involving a directional derivative acting on the remaining factors.
We apply this identity twice to
$
\mathbb{E}[ F \partial_i\phi_\varepsilon(x)  \partial_j\phi_\varepsilon(x) ]
$,
to rewrite this expression in terms of the product of regular observables $B_i^\varepsilon(x)B_j^\varepsilon(x)$ 
and certain additional terms involving derivatives of
$\partial_j\phi_\varepsilon(x)$ and $B_i^\varepsilon(x)$.
The derivatives acting on $F$ vanish by the assumption about separation of the supports. 
The product $B_i^\varepsilon(x)B_j^\varepsilon(x)$ converges
in $L^2(\mu)$ to $\partial_i b(x)\partial_j b(x)$, while the
remaining terms require a cancellation argument.
To this end, we observe that for divergence-free vector fields $V$ only the traceless part of the stress-energy tensor contributes to the Ward identity. It is formally given by
\begin{equation*}
 Q_{ij}
 =
 \partial_i\phi\,\partial_j\phi
 -\tfrac12\delta_{ij}|\nabla\phi|^2.
\end{equation*}
Taking the traceless part completely eliminates the contribution coming from the potential term $P(\phi)$ and leads to cancellations of certain divergent contractions.
This allows us to construct the local observables $A_{ij}$ given by~\eqref{eq:Qrep} and establish the Ward identity~\eqref{eq:ward}.

\subsection{Regularisation of the Ward identity}

Our starting point is the identity
\begin{equation}\label{eq:ward-decomp}
 \mathbb{E}[\delta_V^\varepsilon F]
 = \sum_{i,j}\int \partial_i V_j(x) \,\mathbb{E}[F\, Q_{ij}^\varepsilon(x)]\,\mathrm{d} x
 + R_\varepsilon(V,F),
\end{equation}
where
\begin{equation}\label{eq:Q-def}
 Q_{ij}^\varepsilon(x)=\partial_i\phi_\varepsilon(x)\partial_j\phi_\varepsilon(x)-\tfrac12\delta_{ij}|\nabla\phi_\varepsilon(x)|^2
\end{equation}
and
\begin{equation}\label{eq:R-def}
 R_\varepsilon(V,F) = \sum_j\mathbb{E}\left[F\int V_j(x) U_\varepsilon(x)\partial_j\phi_\varepsilon(x)\,\mathrm{d} x\right],
 \qquad 
  U_\varepsilon=\rho_\varepsilon*W'-W'_\varepsilon.
\end{equation}
Here $W'$ is defined by~\eqref{eq:Wprime} and 
$W'_\varepsilon =\lambda H_3(\phi_\varepsilon;c_\varepsilon)+a\phi_\varepsilon$.
In Section~\ref{sec:replacement-applied} we show that the most singular contribution coming from $Q_{ij}^\varepsilon$ can be rewritten in terms of products of fields of positive regularity $B_i^\varepsilon(x)B_j^\varepsilon(x)$. In Section~\ref{sec:remainder}, we argue that $R_\varepsilon(V,F)\to0$.

To prove~\eqref{eq:ward-decomp}, first note that by truncation, \eqref{eq:SD} extends to products of cylinder polynomials and bounded smooth cylinder observables. 
By mollification together with the moment and convergence assumptions of Theorem~\ref{thm:intrinsic}, it further extends to products of such functions with finitely many Wick powers
$:\!\phi^n\!:\!(f)$, $1\leq n\leq3$, with
\begin{equation*}
 D_h:\!\phi^n\!:\!(f):=n:\!\phi^{n-1}\!:\!(hf).
\end{equation*}

Let $\delta_V^\varepsilon F$ be defined by~\eqref{eq:delta_VF} with $V\cdot\nabla\phi$ replaced by $\rho_\varepsilon*(V\cdot\nabla\phi_\varepsilon)$. 
Then by our moment and convergence assumptions $\delta_V^\varepsilon F\to\delta_V F$ in $L^1$.
Applying~\eqref{eq:SD} with $h=\rho_\varepsilon(x-\cdot)$ and 
$
 G=V_j(x)\partial_j\phi_\varepsilon(x)F
$, 
and summing over $j$ and integrating over $x$, we arrive at
\begin{equation}\label{eq:wardreg}
 \mathbb{E}[\delta_V^\varepsilon F]
 =\mathbb{E}\bigg[F\int((1-\Delta)\phi_\varepsilon+\rho_\varepsilon*W')
  V\cdot\nabla\phi_\varepsilon\,\mathrm{d} x\bigg].
\end{equation}
Note that the derivative of $\partial_j\phi_\varepsilon(x)$ in the direction $h$ vanishes by radial symmetry of the mollifier.
Integrating by parts and using $\operatorname{div} V=0$ we rewrite the contribution involving $((1-\Delta)\phi_\varepsilon) V\cdot\nabla\phi_\varepsilon$
in terms of $\sum_{i,j}\int\partial_i V_j Q_{ij}^\varepsilon$. 
Note that the mass term does not contribute.
By the chain rule,
\begin{equation*}
 \int W'_\varepsilon V\cdot\nabla\phi_\varepsilon\,\mathrm{d} x
 =
 \int V\cdot\nabla W_\varepsilon\,\mathrm{d} x=0,
\end{equation*}
where
$
 W_\varepsilon
 =
 \frac\lambda4 H_4(\phi_\varepsilon;c_\varepsilon)
 +\frac a2H_2(\phi_\varepsilon;c_\varepsilon)
$.
This proves~\eqref{eq:ward-decomp}.

\subsection{Local replacement of field derivatives}

We now prove the replacement identity~\eqref{eq:basic}.
Denote by $C$ the convolution kernel of $(1-\Delta)^{-1}$.
Let $L=\rho C$.
Since $\rho=1$ near the origin, we have
\begin{equation*}
 (1-\Delta)L=\delta_0+r,\qquad r=[1-\Delta,\rho]C\in C_c^\infty(\mathbb{R}^2).
\end{equation*}
Define
\begin{equation}\label{eq:B}
 b=-r*\phi-L*W'.
\end{equation}
Convolution with $L$ satisfies the usual Schauder estimates and improves regularity by two orders.
Hence, $b$ multiplied by any smooth compactly supported function belongs to $L^p(\mu;\mathcal{C}^{2-\kappa})$ for all $\kappa\in(0,1)$ and $1\leq p<\infty$. 
Set
\begin{equation*}
 L_\varepsilon=L*\rho_\varepsilon,\quad
 k_i^\varepsilon(x,y)=\partial_i L_\varepsilon(x-y),\quad
 r_i^\varepsilon(x,y)=\partial_i(r*\rho_\varepsilon)(x-y),\quad
 B_i^\varepsilon=\partial_i(\rho_\varepsilon*b).
\end{equation*}
Since
\begin{equation*}
(1-\Delta_y)k_i^\varepsilon(x,y)=\partial_i\rho_\varepsilon(x-y)
+r_i^\varepsilon(x,y),
\qquad
 B_i^\varepsilon(x)=-\phi(r_i^\varepsilon(x,\cdot))
 -W'(k_i^\varepsilon(x,\cdot)),
\end{equation*}
the integration-by-parts identity~\eqref{eq:SD} gives
\begin{equation}\label{eq:basic}
 \mathbb{E}[\partial_i\phi_\varepsilon(x)G]
 =\mathbb{E}[B_i^\varepsilon(x)G]
  +\mathbb{E}[D_{k_i^\varepsilon(x,\cdot)}G].
\end{equation}
The fields $B_i^\varepsilon$ converge
to $\partial_i b$ in local $L^p(\mu;\mathcal{C}^{1-\kappa})$ (using the
regularity bound on $b$ with a smaller $\kappa$). The second term on
the right-hand side of the above identity vanishes if $G$ is supported
sufficiently far from $x$.

\subsection{Local representatives of the kinetic stress tensor}\label{sec:replacement-applied}

We now use~\eqref{eq:basic} to derive the identity~\eqref{eq:Qsep}, which will allow us to control the limit of the first term on the right-hand side of~\eqref{eq:ward-decomp}.

We write
\begin{equation*}
 W''=\,:\!P^{(2)}(\phi)\!:\,
 =3\lambda:\!\phi^2\!:+a,
\end{equation*}
so that $D_hW'(f)=W''(hf)$.
For a bounded smooth cylinder observable $F$ whose support is disjoint
from the supports of the kernels $k_i^\varepsilon(x,\cdot)$ and
$k_j^\varepsilon(x,\cdot)$, we have
\begin{equation}\label{eq:phi-phi-F}
\begin{aligned}
 \mathbb{E}[\partial_i\phi_\varepsilon(x)\partial_j\phi_\varepsilon(x)F]
  =&\mathbb{E}\big[\big(B_i^\varepsilon(x) B_j^\varepsilon(x)
  -W''(k_i^\varepsilon(x,\cdot)k_j^\varepsilon(x,\cdot))\big)F\big]\\
&+\big(\langle \partial_j\rho_\varepsilon(x-\cdot),k_i^\varepsilon(x,\cdot)\rangle
 -\langle r_i^\varepsilon(x,\cdot),k_j^\varepsilon(x,\cdot)\rangle\big)\mathbb{E}[F].
\end{aligned}
\end{equation}
To see this, note that
\begin{align*}
 \mathbb E[\partial_i\phi_\varepsilon(x)
 \partial_j\phi_\varepsilon(x) F]
 &=
\mathbb E[B_i^\varepsilon(x)
\partial_j\phi_\varepsilon(x) F]
+
\mathbb E[F]\langle\partial_j\rho_\varepsilon(x-\cdot),
k_i^\varepsilon(x,\cdot)\rangle,
\\
 \mathbb E[B_i^\varepsilon(x)\partial_j\phi_\varepsilon(x) F]
 &=
\mathbb E[B_i^\varepsilon(x) B_j^\varepsilon(x) F]
+
\mathbb E[F D_{k_j^\varepsilon(x,\cdot)}B_i^\varepsilon(x)]
\end{align*}
by \eqref{eq:basic} applied with $G=\partial_j\phi_\varepsilon(x) F$ and $G=B_i^\varepsilon(x) F$, and use
$$
D_{k_j^\varepsilon(x,\cdot)}B_i^\varepsilon(x)
=
 -\langle r_i^\varepsilon(x,\cdot),k_j^\varepsilon(x,\cdot)\rangle
 -W''(k_i^\varepsilon(x,\cdot) k_j^\varepsilon(x,\cdot)).
$$
The derivatives acting on $F$ vanish by the assumption about separation of the supports.

By radial symmetry, both deterministic scalar products in the second line of~\eqref{eq:phi-phi-F} are proportional to~$\delta_{ij}$.
Taking the traceless part of both sides of~\eqref{eq:phi-phi-F} gives
\begin{equation}\label{eq:Qreg}
 \mathbb{E}[Q_{ij}^\varepsilon(x)F]
 =\mathbb{E}\big[\big(B_i^\varepsilon(x) B_j^\varepsilon(x)
  -\tfrac12\delta_{ij}|B^\varepsilon(x)|^2
  -(K_{ij}^\varepsilon*W'')(x)\big)F\big],
\end{equation}
where
\begin{equation*}
 K_{ij}^\varepsilon(z)=
 \partial_i L_\varepsilon(z)\partial_j L_\varepsilon(z)
 -\tfrac12\delta_{ij}|\nabla L_\varepsilon(z)|^2.
\end{equation*}
The kernels $K_{ij}^\varepsilon$ are even, have vanishing integral over every circle centred at the origin, and satisfy the bound $|K_{ij}^\varepsilon(z)|\leq c(|z|+\varepsilon)^{-2}$.
For $\varepsilon\in(0,1]$, their supports are contained in a common compact set.
Away from the origin, the kernels converge to the analogous kernels $K_{ij}$ built from $L$ instead of $L_\varepsilon$, whose leading singularities are
\begin{equation*}
 \frac{1}{4\pi^2|z|^2}\left(\frac{z_i z_j}{|z|^2}-\frac{\delta_{ij}}2\right).
\end{equation*}
For $f\in C_c^\infty(\mathbb R^2)$, we have
\begin{equation*}
 (K_{ij}^\varepsilon*f)(y)=
 \int K_{ij}^\varepsilon(z)(f(y-z)-f(y))\,\mathrm{d} z.
\end{equation*}
In particular, $K_{ij}^\varepsilon*f$ converges in $C_c^\infty$ and $K_{ij}$ defines a distribution.

Using $\rho$ fixed above, define
\begin{equation}\label{eq:Qrep}
 A_{ij}=\int \rho(y)\big(\partial_i b\,\partial_j b
   -\tfrac12\delta_{ij}|\nabla b|^2\big)(y)\,\mathrm{d} y
   -W''(K_{ij}*\rho).
\end{equation}
Note that the observables $A_{ij}$ form a symmetric traceless matrix of real local observables with all finite moments by the
regularity of $b$ and the moment bounds on $W''$. 
Since the kernels defining $b$ and $\rho$ are radial, we obtain 
$\vartheta_k A_{ij}=(-1)^{\delta_{ik}+\delta_{jk}}A_{ij}$.

For $\ell$ sufficiently large, depending only on the support of $\rho$,
integrating \eqref{eq:Qreg} against $\rho(\cdot-y)$
and using translation covariance gives
\begin{equation}\label{eq:Qsep}
 \lim_{\varepsilon\downarrow0}
 \sup_{\substack{y\in\mathbb{R}^2,
 \operatorname{dist}(y,\operatorname{supp}F)>\ell}}
 \left|
 \mathbb{E}[F Q_{ij}^\varepsilon(\rho(\cdot-y))]
 -
 \mathbb{E}[F\tau_y A_{ij}]
 \right|=0,
\end{equation}
where $Q_{ij}^\varepsilon(\rho(\cdot-y))=\int \rho(x-y)Q_{ij}^\varepsilon(x)\,\mathrm{d} x$.
The convergence follows from the convergence of $B_i^\varepsilon$
and $K_{ij}^\varepsilon*\rho$, proved above, and translation invariance.

\subsection{Vanishing of the interaction contribution}\label{sec:remainder}

Recall the definition of the remainder $R_\varepsilon(V,F)$ in~\eqref{eq:R-def}.
In this subsection, fix $\kappa\in(0,1/3)$.
First note that $U_\varepsilon=\rho_\varepsilon*W'-W'_\varepsilon$ converges to zero in $L^p(\mu;\mathcal C^{-\kappa}_{\mathrm{loc}})$.
Since $\partial_j\phi_\varepsilon$ converges to a distribution, controlling the limit of the product 
$U_\varepsilon\partial_j\phi_\varepsilon$ is problematic.
To overcome this difficulty we apply the identity~\eqref{eq:basic} with $G=U_\varepsilon(x)F$ to obtain
\begin{equation*}
 \mathbb{E}[F U_\varepsilon(x) \partial_j\phi_\varepsilon(x)]
 =
 \mathbb{E}[F U_\varepsilon(x) B_j^\varepsilon(x)]
 +
 \mathbb{E}[U_\varepsilon(x) D_{k_j^\varepsilon(x,\cdot)}F]
 +
 \mathbb{E}[F D_{k_j^\varepsilon(x,\cdot)}U_\varepsilon(x)].
\end{equation*}
The first two terms on the right-hand side vanish after integration against $V_j$
as $\varepsilon\downarrow0$. Indeed, $B_j^\varepsilon$ and $x\mapsto D_{k_j^\varepsilon(x,\cdot)}F$ are locally uniformly
bounded in $L^p(\mu;\mathcal C^{1-2\kappa})$, so these terms
can be controlled by the Besov product estimate.
It remains to analyse the third term.
Writing
$
 W''_\varepsilon
 =3\lambda H_2(\phi_\varepsilon;c_\varepsilon)+a
$,
we get
\begin{equation*}
 D_{k_j^\varepsilon(x,\cdot)}U_\varepsilon(x)=W''(\rho_\varepsilon(x-\cdot)k_j^\varepsilon(x,\cdot))-W''_\varepsilon(x)\int_{\mathbb{R}^2}\rho_\varepsilon(x-y)k_j^\varepsilon(x,y)\,\mathrm{d}y.
\end{equation*}
The second term vanishes by symmetry, since $\rho_\varepsilon$ is even and $\partial_j L_\varepsilon$ is odd.
Hence, by Fubini's theorem,
\begin{equation*}
 R_\varepsilon(V,F)
 =
  \mathbb{E}[F W''(Y_\varepsilon)] + o(1),
 \qquad
 Y_\varepsilon(y)
 =
 \int_{\mathbb{R}^2}
 V(y+z)\cdot\nabla L_\varepsilon(z)
 \rho_\varepsilon(z)\,\mathrm{d}z.
\end{equation*}

The crucial observation is that $Y_\varepsilon$ vanishes identically. 
Indeed, since both $\rho_\varepsilon$ and $L_\varepsilon$ are radial, the vector field 
$\rho_\varepsilon\nabla L_\varepsilon$ 
is the gradient of a smooth compactly supported radial function $H_\varepsilon$.
Hence, integration by parts gives
\begin{equation*}
 Y_\varepsilon(y)
 =
 -\int_{\mathbb{R}^2}
 H_\varepsilon(z) \operatorname{div}V(y+z)\,\mathrm{d}z =0.
\end{equation*}
We conclude that $R_\varepsilon(V,F) \to 0$.

\subsection{Proof of Proposition~\ref{prop:ward}}

By \eqref{eq:ward-decomp}, the symmetry of the matrix $Q^\varepsilon$ and
the convergence $R_\varepsilon(V,F)\to0$, we have
\begin{equation*}
 \mathbb{E}[\delta_V F]
 =
 \lim_{\varepsilon\downarrow0}
 \sum_{i,j}\int_{\mathbb{R}^2}
 e(V)_{ij}(x)\,
 \mathbb{E}[F Q_{ij}^\varepsilon(x)]\,\mathrm{d}x.
\end{equation*}
To use~\eqref{eq:Qsep}, we need to replace $Q_{ij}^\varepsilon(x)$ by their smeared versions $Q_{ij}^\varepsilon(\rho(\cdot-x))$. 
To this end, we apply the above identity to the vector field $\tilde V=\rho*V$.
Note that $\tilde V$ is a smooth, compactly supported and divergence-free vector field. 
Since $\Delta V=2\operatorname{div}e(V)$ for divergence-free vector fields, $V$ is harmonic in the region where the symmetric gradient $e(V)$ vanishes.
Choosing $\ell$ larger than the radius of the support of $\rho$, we obtain by the mean-value property of harmonic functions, the radial symmetry of $\rho$ and the normalization $\int\rho\,\mathrm{d}x=1$ that $V=\rho * V=\tilde V$ in a neighbourhood of $\operatorname{supp}F$.
Consequently, $\delta_{\tilde V}F=\delta_VF$.

Since $e(\tilde V)=\rho*e(V)$, by Fubini's theorem 
\begin{equation*}
 \mathbb{E}[\delta_V F]
 =
 \lim_{\varepsilon\downarrow0}
 \sum_{i,j}\int_{\mathbb{R}^2}
 e(V)_{ij}(x)\,
 \mathbb{E}[F Q_{ij}^\varepsilon(\rho(\cdot-x))]\,\mathrm{d}x.
\end{equation*}
The desired identity~\eqref{eq:ward} follows now from \eqref{eq:Qsep}.

\section{Rotational invariance from reflection positivity}\label{sec:IR}

To prove rotational invariance it suffices to show
\begin{equation}\label{eq:infinitesimal-rotation}
 \mathbb{E}[\delta_K F]=0,
\qquad
K(x)=(-x_2,x_1),
\end{equation}
for every bounded smooth cylinder observable $F$.
To apply~\eqref{eq:ward} we need a suitable compactly supported and divergence-free approximation of~$K$. 
Fix an even bump function $\chi\in C_c^\infty(\mathbb{R})$ equal to one on $[-1,1]$ and set 
$\chi_T(v)=\chi(v/T)$, $\eta(v)=\frac{1}{2}v^2\chi(v)$ and $\eta_R(v)=R^2\eta(v/R)$.
Define
\begin{equation*}
 \psi_{R,T}(x)=\eta_R(x_1)\chi_T(x_2)+\chi_T(x_1)\eta_R(x_2),\qquad
 V_{R,T}=(-\partial_2\psi_{R,T},\partial_1\psi_{R,T}).
\end{equation*}
The field $V_{R,T}$ is divergence-free and coincides with $K(x)$ on the square of side length $2\min(R,T)$ centred at the origin. 
For large $R,T$, the support of its symmetric gradient $e(V_{R,T})$ is at distance greater than~$\ell$ from the support of $F$. 
Applying Proposition~\ref{prop:ward} to $V_{R,T}$ and using symmetry and vanishing of the trace of $(A_{ij})$, we arrive at
\begin{equation}\label{eq:angular}
 \mathbb{E}[\delta_K F]=\int_{\mathbb{R}^2}\big(2C_{22}\partial_1\partial_2\psi_{R,T}
 +C_{12}(\partial_1^2-\partial_2^2)\psi_{R,T}\big)
 \,\mathrm{d}x,
 \qquad
 C_{ij}(x)=\mathbb{E}[F\tau_x A_{ij}].
\end{equation}
Note that $\partial_1\partial_2\psi_{R,T}$ is odd in both coordinates, and $(\partial_1^2-\partial_2^2)\psi_{R,T}$ is even in both.
Since $A_{22}$ is even and $A_{12}$ odd under both reflections, reflection invariance shows that the right-hand side depends only on
$\frac14(1-\vartheta_1)(1-\vartheta_2)F$.
Hence, with no loss of generality we assume $F=\frac14(1-\vartheta_1)(1-\vartheta_2)F$.

Expanding the derivatives in \eqref{eq:angular} gives
\begin{equation}\label{eq:two-limits}
 \mathbb{E}[\delta_K F]=\int \big(\eta_R''(x_1)\chi_T(x_2)- \chi_T(x_1)\eta_R''(x_2)\big)C_{12}(x)\,\mathrm{d}x+E_{R,T},
\end{equation}
with the cutoff error
\begin{equation}\label{eq:angular-error}
\begin{aligned}
 E_{R,T}={}&2\int\big(\eta_R'(x_1)\chi_T'(x_2)+\chi_T'(x_1)\eta_R'(x_2)\big)
                  C_{22}(x)\,\mathrm{d}x\\
 &+\int\big(\chi_T''(x_1)\eta_R(x_2)-\eta_R(x_1)\chi_T''(x_2)\big)
                  C_{12}(x)\,\mathrm{d}x.
\end{aligned}
\end{equation}
All integrals in $x$ without a specified domain are over $\mathbb{R}^2$.
We will take $T=R^5$ and let $R\to\infty$.
To establish \eqref{eq:infinitesimal-rotation}, it suffices to prove that both contributions on the right-hand side of
\eqref{eq:two-limits} tend to zero.
\begin{enumerate}
 \item To show that the integral in \eqref{eq:two-limits} tends to zero, we prove that $x\mapsto RT\,C_{12}(R x_1,T x_2)$ converges in $\mathcal{S}'(\mathbb{R}^2)$ as $\min(R,T)\to\infty$ to a multiple of the Dirac delta, independently of the relative growth rates of $R$ and $T$.
 Since $\eta_R''(v)=\eta''(v/R)$ and $\eta''(0)=\chi(0)=1$,
 the two terms in the integral in \eqref{eq:two-limits} converge to the same limit and cancel.
 \item To control the error $E_{R,T}$, we exploit the fact that  each of its terms contains a derivative of the cutoff $\chi_T$.
 Choosing $T$ sufficiently large relative to $R$ makes these
 terms negligible.
\end{enumerate}
Recall that $F$ and $A_{12}$ are odd under both coordinate reflections (we call such observables double-odd), whereas $A_{22}$ is even under both.
Thus $C_{12}$ is a correlation between two double-odd observables,
while in $C_{22}$ only one of the observables is double-odd.
We use the fact that reflection positivity provides stronger estimates in the former case.

\subsection{Spatial averages and correlation scaling limits}

In this subsection we use only translation invariance and reflection positivity in the two coordinate directions and assume that all observables are real.
By density and Cauchy--Schwarz, reflection positivity extends to $L^2(\mu)$
observables supported in the open half-plane. 
We use the fact that translations are strongly continuous on $L^2(\mu)$.
We write $\left\|\cdot\right\|_2$ for the $L^2(\mu)$ norm of observables, and $\left\|\cdot\right\|_{L^p(\mathbb{R})}$ for norms of deterministic weights.
Let $e_1,e_2$ be the coordinate unit vectors. 
Set
\begin{equation*}
 M_i(g)G=\int_{\mathbb{R}}g(s)\tau_{se_i}G\,\mathrm{d} s,
 \qquad i\in\{1,2\}.
\end{equation*}
For $g\in L^1(\mathbb{R})$, the integral is understood as a Bochner integral in $L^2(\mu)$. The second lemma establishes a stronger bound for local reflection-odd observables,
allowing us to extend the map $g\mapsto M_i(g)G$ by continuity to all of $L^2(\mathbb{R})$.

\begin{lemma}\label{lem:average-L1}
For every $G\in L^2(\mu)$ and $g\in L^1(\mathbb{R})$, we have
\begin{equation}\label{eq:average-L1}
 \left\|M_i(g)G\right\|_2
 \leq \left\|G\right\|_2\left\|g\right\|_{L^1(\mathbb{R})}. 
\end{equation}
\end{lemma}
\begin{proof}
The bound follows from the triangle inequality and translation invariance.
\end{proof}

\begin{lemma}\label{lem:average-L2}
Fix $i\in\{1,2\}$. Let $G\in L^2(\mu)$ be a real observable odd under $\vartheta_i$ and supported in the strip $|x_i|<d/2$, for some $d>0$.
Then
\begin{equation}\label{eq:negative-correlation}
  C_i^G(s):=\mathbb{E}[G\tau_{s e_i}G]\leq0,
  \qquad |s|>d.
\end{equation}
Moreover, for every real $g\in L^2(\mathbb{R})$, we have
 \begin{equation}\label{eq:average-L2}
  \left\|M_i(g)G\right\|_2\leq 2\sqrt d\,\left\|G\right\|_2\left\|g\right\|_{L^2(\mathbb{R})}.
 \end{equation}
\end{lemma}
\begin{proof}
 For $s>d$, the observable $H=\tau_{se_i/2}G$ is supported in the  positive half-plane. Since $G$ is odd under $\vartheta_i$, we have  $\vartheta_i H=-\tau_{-se_i/2}G$. 
 By reflection positivity and translation invariance, 
 $0\leq\mathbb{E}[(\vartheta_i H)H]=-C_i^G(s)$.
 Since $C_i^G$ is even, this proves \eqref{eq:negative-correlation}.

 Using~\eqref{eq:negative-correlation} and the Cauchy--Schwarz inequality, we obtain for nonnegative compactly supported $g\in L^2(\mathbb{R})$,
 \begin{align*}
  \left\|M_i(g)G\right\|_2^2
  &=\iint g(t)g(s)C_i^G(t-s)\,\mathrm{d} t\mathrm{d} s
  \leq\left\|G\right\|_2^2\int_{-d}^d\int_{\mathbb{R}}g(s+r)g(s)\,\mathrm{d} s\mathrm{d} r\\
  &\leq 2d\left\|G\right\|_2^2\left\|g\right\|_{L^2(\mathbb{R})}^2.
 \end{align*}
 Applying this estimate to the positive and negative parts proves~\eqref{eq:average-L2}.
\end{proof}

Note that for $G$ odd under $\vartheta_i$, the estimate for $\left\|M_i(g)G\right\|_2$ improves from an $L^1$ to an $L^2$ norm of the weight. This is used crucially in the proof of the lemma below and also when estimating~\eqref{eq:angular-error}.

\begin{lemma}\label{lem:block-limit}
 Let $G,F\in L^2(\mu)$ be local observables odd under both coordinate
 reflections. There exists $J_{G,F}\in\mathbb R$ such that
 \begin{equation}\label{eq:correlation-scaling}
  RT\,\mathbb{E}[G\tau_{(R\,\cdot,T\,\cdot)}F]
  \longrightarrow J_{G,F}\,\delta_0
  \qquad\text{in }\mathcal{S}'(\mathbb{R}^2),\quad \min(R,T)\to\infty.
 \end{equation}
\end{lemma}
\begin{proof}
 By reflection and translation invariance and polarisation we may assume $F=G$.
 Define
 \begin{equation*}
  V_G(r,s)=
  \left\|\int_{[0,|r|]\times[0,|s|]}\tau_x G\,\mathrm{d}x\right\|_2^2,
  \qquad r,s\in\mathbb R.
 \end{equation*}
 By translation invariance and reflection invariance, we have
 \begin{equation*}
  V_G(r,s)=4\int_0^{|r|}\int_0^{|s|}
  (|r|-u)(|s|-v)\,\mathbb{E}[G\tau_{(u,v)} G]\,\mathrm{d}v\,\mathrm{d}u.
 \end{equation*}
 Note that for even $f\in C(\mathbb R)$ and $H(r):=\int_0^{|r|}(|r|-u)f(u)\,\mathrm du$, we have $H'(r)=\int_0^r f(u)\,\mathrm du$ and $H''(r)=f(r)$. 
 Hence, 
 \begin{equation*}
  \mathbb{E}[G\tau_x G]=\frac14\partial_1^2\partial_2^2 V_G(x).
 \end{equation*}
 As a result, since $\partial_1^2\partial_2^2(|x_1||x_2|)=4\delta_0$, to conclude~\eqref{eq:correlation-scaling} it is enough to prove that
 \begin{equation}\label{eq:V_G-convergence}
  \frac{V_G(Rx_1,Tx_2)}{RT}
  \longrightarrow J_G\,|x_1||x_2|
  \qquad\text{in }\mathcal{S}'(\mathbb{R}^2),
  \quad \min(R,T)\to\infty.
 \end{equation}
 Without exploiting oddness, we get the crude bound
 $
  V_G(r,s)\leq r^2s^2\|G\|_2^2
 $.
 The main reason for introducing $V_G$ is the fact that by using oddness of~$G$ and applying \eqref{eq:average-L2} successively in the two coordinate directions, we obtain a much better bound
 \begin{equation*}
  V_G(r,s)\leq16d^2\,rs\,\|G\|_2^2,
  \qquad r,s\geq 0,
 \end{equation*}
 where $d>0$ is chosen such that $G$ is supported in the square $(-d/2,d/2)^2$. 
 Hence, by dominated convergence~\eqref{eq:V_G-convergence} follows from
 \begin{equation}\label{eq:V_G-pointwise}
  \frac{V_G(r,s)}{rs}\longrightarrow J_G
  \qquad\text{as }\min(r,s)\to\infty.
 \end{equation}
 It remains to establish~\eqref{eq:V_G-pointwise}.

 Let $s>0$. Setting $G_s=\int_0^s\tau_{ve_2}G\,\mathrm{d}v$, by translation
 invariance we obtain
 \begin{equation*}
  V_G(r,s)
  =2\int_0^r(r-v)\mathbb{E}[G_s\tau_{ve_1}G_s]\,\mathrm{d}v,
 \end{equation*}
 Since $G_s$ is odd under the first coordinate reflection and
 remains supported in the strip $|x_1|<d/2$, by~\eqref{eq:negative-correlation} we obtain
 \begin{equation*}
  \partial_r^2 V_G(r,s)
  =2\mathbb{E}[G_s\tau_{re_1}G_s]\leq0,
  \qquad r>d.
 \end{equation*}
 Upon exchanging the coordinates, we get
 $\partial_s^2 V_G(r,s)\leq0$ for $s>d$.

 Observe that for a nonnegative concave function $H$ on $[d,\infty)$ and $d<r<\bar r$, we have
 \begin{equation*}
  H(r)\geq\frac{r-d}{\bar r-d}H(\bar r)+\frac{\bar r-r}{\bar r-d}H(d)
  \geq
  \frac{r-d}{\bar r-d}H(\bar r).
 \end{equation*}
 Hence, $r\mapsto H(r)/(r-d)$ is nonincreasing. 
 Applying this observation to $V_G$ in both variables, we conclude that
 \begin{equation*}
  \frac{V_G(r,s)}{(r-d)(s-d)}
 \end{equation*}
 is nonnegative and nonincreasing in both variables for $r,s>d$.
 It therefore converges to its infimum as $\min(r,s)\to\infty$,
 which proves~\eqref{eq:V_G-pointwise}.
\end{proof}

\subsection{Proof of Theorem~\ref{thm:intrinsic}}

To conclude rotational invariance we need to prove vanishing of~\eqref{eq:two-limits}. For local observables~$G,H\in L^2(\mu)$ and compactly supported real weights $g,h$, translation invariance and the Cauchy--Schwarz inequality give
\begin{equation*}
 \left|\int_{\mathbb{R}^2}g(x_1)h(x_2)\mathbb{E}[G\tau_x H]
  \,\mathrm{d}x\right|
 =\left|\mathbb{E}[(M_1(\check g)G)(M_2(h)H)]\right|
 \leq
  \left\|M_1(\check g)G\right\|_2
  \left\|M_2(h)H\right\|_2,
\end{equation*}
where $\check g(s)=g(-s)$.
The same argument, with the roles of the two coordinate directions interchanged, gives the alternative bound
$\|M_2(\check h)G\|_2\|M_1(g)H\|_2$, where $\check h(s)=h(-s)$.

For the terms in \eqref{eq:angular-error} containing $C_{22}$, apply
Lemma~\ref{lem:average-L2} to $F$ in the direction of the cutoff $\chi'_T$ and Lemma~\ref{lem:average-L1} to $A_{22}$ in the other direction.
For example,
\begin{align*}
 \left|\int \eta_R'(x_1)\chi_T'(x_2)C_{22}(x)\,\mathrm{d}x\right|
 &\leq\left\|M_2(\chi_T')F\right\|_2\left\|M_1(\eta_R')A_{22}\right\|_2\\
 &\lesssim\left\|\chi_T'\right\|_{L^2(\mathbb{R})}\left\|\eta_R'\right\|_{L^1(\mathbb{R})}
 \lesssim R^2 T^{-1/2}.
\end{align*}
For the terms containing $C_{12}$, both observables are double-odd, 
so we apply Lemma~\ref{lem:average-L2} to both factors. For example,
\begin{align*}
 \left|\int\chi_T''(x_1)\eta_R(x_2)C_{12}(x)\,\mathrm{d}x\right|
 &\leq\left\|M_1(\chi_T'')F\right\|_2\left\|M_2(\eta_R)A_{12}\right\|_2\\
 &\lesssim\left\|\chi_T''\right\|_{L^2(\mathbb{R})}\left\|\eta_R\right\|_{L^2(\mathbb{R})}
 \lesssim R^{5/2}T^{-3/2}.
\end{align*}
Consequently,
\begin{equation*}
 |E_{R,T}|\lesssim R^2T^{-1/2}+R^{5/2}T^{-3/2}\longrightarrow0
 \qquad\text{for }T=R^5,\ R\to\infty.
\end{equation*}
Finally, Lemma~\ref{lem:block-limit} implies that the integral in~\eqref{eq:two-limits} tends to zero.
This proves \eqref{eq:infinitesimal-rotation}.
Applying this identity to rotated cylinder observables and integrating with respect to the rotation angle, we conclude that $\mu$ is rotationally invariant. 
Together with translation and reflection invariance, this proves Euclidean invariance.

\paragraph{AI disclosure statement.} 
An AI model was used to help the author understand the argument for rotational invariance developed in~\cite{YM1,YM2}, on which this work is based, as well as the arguments presented in~\cite{RPM1,Sigma}. 
It was also used to search the literature, review the entire manuscript after its completion, correct some mathematical errors, improve presentation as well as prepare the bibliographic entries. 
The author takes full responsibility for the content of the paper.

\end{document}